\documentclass[sigconf,nonacm]{acmart}

\usepackage{graphicx}
\usepackage{textcomp}
\usepackage{xcolor}
\usepackage{makecell}
\usepackage{amsmath}
\usepackage{soul}
\usepackage{booktabs}
\usepackage{tabularx}
\usepackage{color}
\usepackage{graphicx}
\usepackage{url}
\usepackage{amsthm}
\usepackage{enumerate}
\usepackage{siunitx}
\usepackage{threeparttable}
\usepackage{multirow}
\usepackage[normalem]{ulem}
\usepackage{tikz}
\usetikzlibrary{shapes,arrows}

\usepackage{colortbl}
\usepackage{xspace}
\usepackage{graphics}
\usepackage{subcaption}
\usepackage{bm}
\usepackage{enumitem}
\usepackage{algorithm}
\usepackage{algpseudocode}
\usepackage{bigstrut}
\usepackage[font=small,labelfont=bf]{caption}
\usepackage{adjustbox}

\makeatletter
\DeclareRobustCommand*\cal{\@fontswitch\relax\mathcal}
\makeatother

\begin{document}
\pagestyle{plain}
\title{Yield-Aware I/O Planning for Hybrid-Bonded Chiplets}

\author{Alexander Phillip Graening}
\email{agraening@ucla.edu}
\affiliation{%
  \department{Department of Electrical and Computer Engineering}
  \institution{University of California, Los Angeles}
  \city{Los Angeles}
  \state{California}
  \country{USA}
}

\author{Jialong Chen}
\email{cain011231@ucla.edu}
\affiliation{%
  \department{Department of Electrical and Computer Engineering}
  \institution{University of California, Los Angeles}
  \city{Los Angeles}
  \state{California}
  \country{USA}
}
\author{Zhichao Chen}
\email{zhichaochen@ucla.edu}
\affiliation{%
  \department{Department of Electrical and Computer Engineering}
  \institution{University of California, Los Angeles}
  \city{Los Angeles}
  \state{California}
  \country{USA}
}
\author{Marko Simicic}
\email{Marko.Simicic@imec.be}
\affiliation{%
  \institution{imec}
  \city{Leuven}
  \country{Belgium}
}

\author{Jooyeon Jeong}
\email{jooyeon37@ucla.edu}
\affiliation{%
  \department{Department of Electrical and Computer Engineering}
  \institution{University of California, Los Angeles}
  \city{Los Angeles}
  \state{California}
  \country{USA}
}
\author{Puneet Gupta}
\email{puneetg@ucla.edu}
\affiliation{%
  \department{Department of Electrical and Computer Engineering}
  \institution{University of California, Los Angeles}
  \city{Los Angeles}
  \state{California}
  \country{USA}
}


\begin{abstract}
As semiconductor integration evolves toward 3D-stacked chiplet architectures with increasing numbers of individual dies, bonding yield has become a critical issue. This paper augments a bonding yield model with electrostatic discharge (ESD) risk, die edge defect, and mechanical stress models, and shows that bonding failures are pad-location-dependent. Using this yield model, we develop an I/O optimization framework that identifies high-risk regions and guides pin assignment to mitigate failures in multi-chiplet architectures while respecting reach-dependent I/O placement constraints. Our results demonstrate improvements in yield of up to 19.9\%pt on an example system compared to random bump assignment.\par
\end{abstract}
\maketitle



\section{Introduction} \label{sec:introduction}

With the rapid expansion of AI applications across diverse domains \cite{jeong2025mlff}, the demand for advanced packaging to integrate more compute within a single package has increased. To meet these demands while maintaining close to monolithic performance, advanced packaging focuses on higher I/O density. As the I/O density increases and multiple dies may be bonded in a single system, it is critical to maximize the yield of the bonds. This makes the importance of I/O pin placement even more pronounced, determining not only electrical performance but also the yield and reliability of the package.\par

\begin{figure}[t]
    \centering
    \begin{subfigure}{1.0\linewidth}
        \centering
        \includegraphics[width=\linewidth]{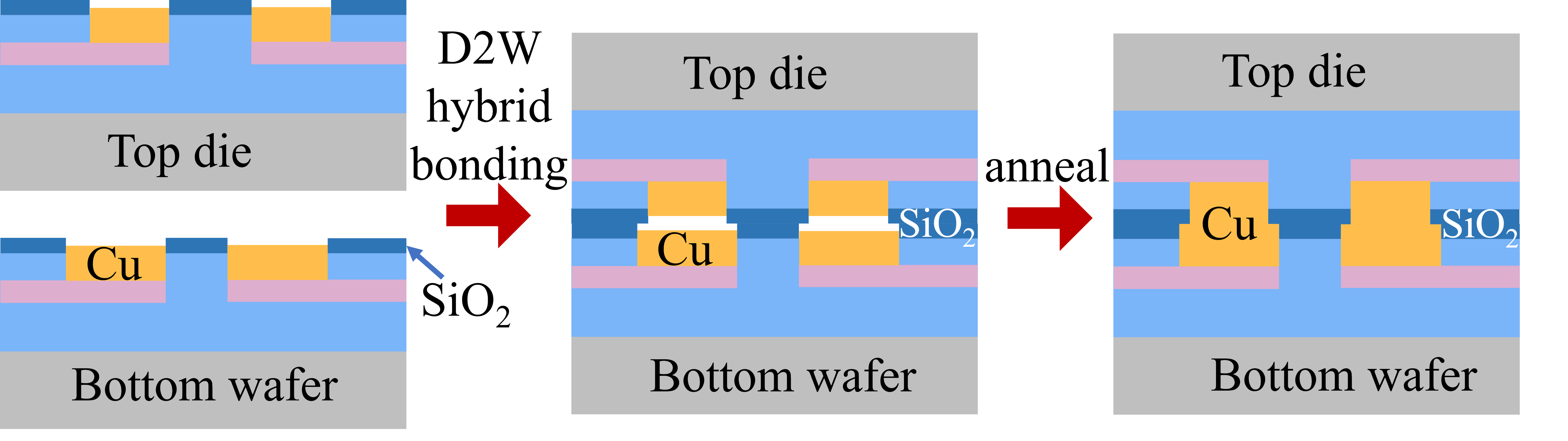}
        \Description{}
        \label{fig:hybrid_bonding_diagram}
    \end{subfigure}
    \vspace{-20pt}
    \caption{Schematic diagram of the hybrid bonding process}
    \label{fig:HB}
    \vspace{-10pt}
\end{figure}

Hybrid bonding has recently emerged as a key technology for next-generation fine-pitch integration. TSMC (SoIC-X), Intel (Foveros Direct)~\cite{HB_companies}, and Samsung (X-Cube)~\cite{HB_samsung} have adopted this technique to enable sub-10~$\mu$m interconnect pitches through direct Cu--Cu connections. Fig.~\ref{fig:HB} illustrates the hybrid bonding process. Since the dielectric surface protrudes slightly above the recessed Cu pads, dielectric--dielectric contact forms first to create the initial bond at room temperature, which is commonly referred to as low-temperature bonding. During annealing, the Cu pads expand and fuse, forming the Cu--Cu bonds.

Bonding failures in hybrid bonding have been extensively studied \cite{review_sip_ap_2024, Nowakowski2025_strain_failure}, with major causes including misalignment, particle contamination, Cu recess variation, surface roughness, thermomechanical stress and warpage, and electrostatic discharge (ESD). Recent work, YAP \cite{chen2025}, models hybrid bonding yield but does not account for several important failure mechanisms, especially ESD and thermomechanical effects. We extend YAP to incorporate ESD-induced failures during bonding, local thermomechanical stress, and long-range thermomechanical warpage. \par

ESD failures have been recognized as a critical challenge in advanced packaging~\cite{ESD_importance, ESD_importance_2}. As I/O pitch continues to shrink, providing adequate ESD protection within the limited I/O cell area becomes increasingly difficult~\cite{ESD_io}. Meanwhile, local variations in Cu density and mismatches in coefficients of thermal expansion (CTE) can induce non-uniform stress across the die, potentially leading to curvature and delamination~\cite{Cheng2018_anelasticity_Cu_warpage, 2021_Cu_warpage, Park2016_CuDB_delamination}. Because these bonding failure mechanisms are layout dependent, careful I/O placement is preferable to mitigate the yield loss. To the best of our knowledge, however, this yield-driven I/O planning problem has not been studied for hybrid bonding.

The contributions of our work can be summarized as follows:
\begin{itemize}
    \item We substantially improve an open-source hybrid bonding yield model (YAP) by developing a novel ESD failure model and integrating a more comprehensive thermomechanical failure model.
    \item We show that yield is I/O-layout-dependent and develop a flexible I/O optimization framework for improving existing I/O bump maps that provides up to 19.9 percentage-point yield improvement.
    \item We provide design guidelines for I/O planning for multi-chiplet systems in advanced packaging, supported by model analysis and optimization results.
\end{itemize}

\section{Modeling of Layout-Dependent Yield in Hybrid Bonding} 
\label{sec:key_factors_for_layout_dependent_yield_in_hybrid_bonding}

To model layout-dependent yield, we incorporate both ESD-induced and mechanical failures in addition to the yield-limiting factors considered in YAP~\cite{chen2025}. One of the primary failure mechanisms in hybrid bonding arises from particles during dielectric bonding. Because of the high planarity of silicon wafers, a single particle can create a large unbonded region, or void, as detailed in~\cite{Nagano2022}, leading to spatially correlated bond failures. As observed in~\cite{chen2025}, such spatial clustering implies that grouping critical pads can reduce die-failure probability.

\begin{figure}[b]
    \centering
    \includegraphics[width=1\linewidth]{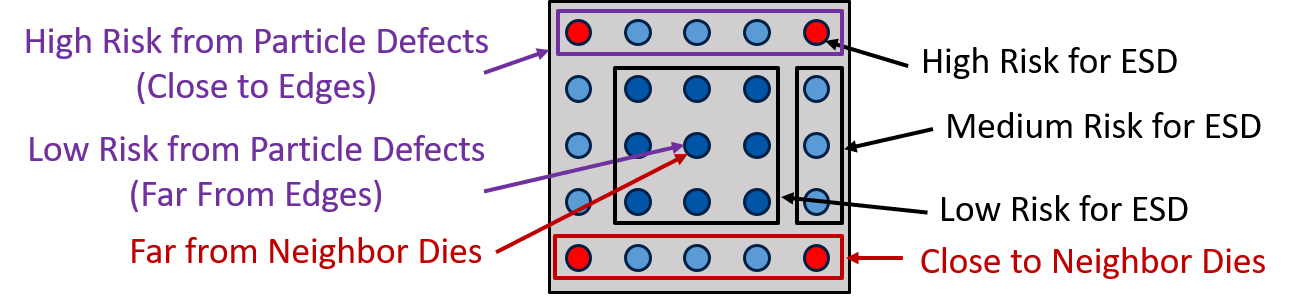}
    \Description{}
    \caption{Location-dependent yield and reliability for I/Os.}
    \label{fig:io_considerations}
    
\end{figure}

We further adopt the misalignment model and the particle distribution model in YAP~\cite{chen2025}, and incorporate Cu recess variation and surface roughness to predict ESD- and stress-induced bonding failures. Since the impact of these factors varies across locations, as shown in Fig.~\ref{fig:io_considerations}, they must be considered jointly.


\subsection{Redundancy}\label{subsec:key_factors_for_layout_dependent_yield_in_hybrid_bonding-redundancy}

Redundancy is an effective means of improving yield by assigning multiple pads or I/O cells to critical signals, but the appropriate redundancy strategy depends on the underlying failure mechanism. ESD-induced failures typically damage the I/O cell itself, so duplicating pads alone does not provide effective protection unless the I/O cell is also duplicated. By contrast, mechanical failures caused by CTE mismatch or particle-induced voids generally affect individual pads, making it possible for a single I/O cell to support redundant pads. Our framework explicitly distinguishes between these two types of redundancy.
\subsection{Particle-Induced Failure}
In hybrid bonding, the dielectric interface is highly sensitive to particle contamination, since even a small trapped particle can create a disproportionately large void and induce opens across multiple neighboring bumps \cite{Nagano2022}. This failure mode is particularly important in 2.5D integration, where dicing exposes the die edge to additional debris \cite{lau2026current}. The effective particle density depends strongly on the singulation process, with laser ablation, stealth dicing, and plasma dicing producing different levels and types of edge damage and residue.

Besides particles, prior studies have shown that gas expelled from the closing interface undergoes adiabatic depressurization near the edge, leading to condensation of water droplets that also form voids \cite{Nagano2022}. This mechanism may likewise occur in D2W bonding because the edge conditions are similarly non-uniform. From a yield standpoint, particle- and droplet-induced voids are equivalent, as both locally disrupt dielectric bonding. Motivated by observations of elevated edge defectivity, we assume a spatially varying particle density that increases linearly toward the die edge within a characteristic distance \cite{jeremy2022}. The particle density at location $(x,y)$ is then given by:
\begin{equation}
  D_t(x,y) =
  \begin{cases}
    D_0, & d(x,y) \ge w \\[6pt]
    D_0 + (D_1 - D_0)\left(1 - {d(x,y)}/{w}\right), & d(x,y) < w
  \end{cases}
\end{equation}
where $d(x,y)$ is the distance to the die edge, $w$ is the edge-affected width, and $D_0$ and $D_1$ are the interior and edge particle densities, respectively. Governed by the dicing process and related to the scribe-line width, $w$ is typically on the order of \SI{300}{\micro\meter} \cite{jeremy2022}.

Following \cite{chen2025}, the void radius $r(t)$ is determined by the particle thickness $t$, and the pad-level yield is evaluated using the particle-thickness distribution $f_t(t)$ and the pad-level critical area $A_p$. With the spatially varying particle density proposed here, the average defect count at $(x,y)$ is:
\begin{equation}
\Lambda(x,y)=D_t(x,y)\cdot\int_{t_0}^{\infty}A_{p}\!\left(r(t)\right)f_t(t)\,\mathrm{d}t.
\end{equation}
Based on the Poisson yield model \cite{koren2002defect}, the pad-level yield at $(x,y)$ due to void formation can be expressed as:
\begin{equation}
    Y_{void,pad}(x,y)=\exp\left(-\Lambda(x,y)\right).
\end{equation}

\subsection{ESD-Induced Failure} \label{subsec:key_factors_for_layout_dependent_yield_in_hybrid_bonding-esd_event_probability}

Despite manufacturing controls such as ionizers, typically targeting charge levels of -35 to +35 V \cite{santiagoe2025ionizer}, ESD events may still occur during chiplet bonding~\cite{ESD_IMEC}. In hybrid bonding, dielectric contact often precedes Cu--Cu contact because of Cu recess, yet arc discharge may still occur. Prior work~\cite{Babrauskas2013} indicates that, at pad-scale separations, arcing can occur well below the nominal air-breakdown voltage, suggesting that the event is governed primarily by pad proximity. Since ESD pulses last only 1--200 ns, whereas bonding waves propagate at 5--40 mm/s~\cite{ESD_market,Sato2024}, the bonding front advances by less than \SI{8}{\nano\meter} during a discharge. Therefore, the first arcing location is expected to dominate the event and dissipate most of the stored charge. If no discharge occurs during dielectric bonding, a later discharge is less likely because the dies remain in contact long enough for residual charge to leak gradually through the dielectric.

\begin{figure}[t]
    \centering
    \includegraphics[width=1\columnwidth]{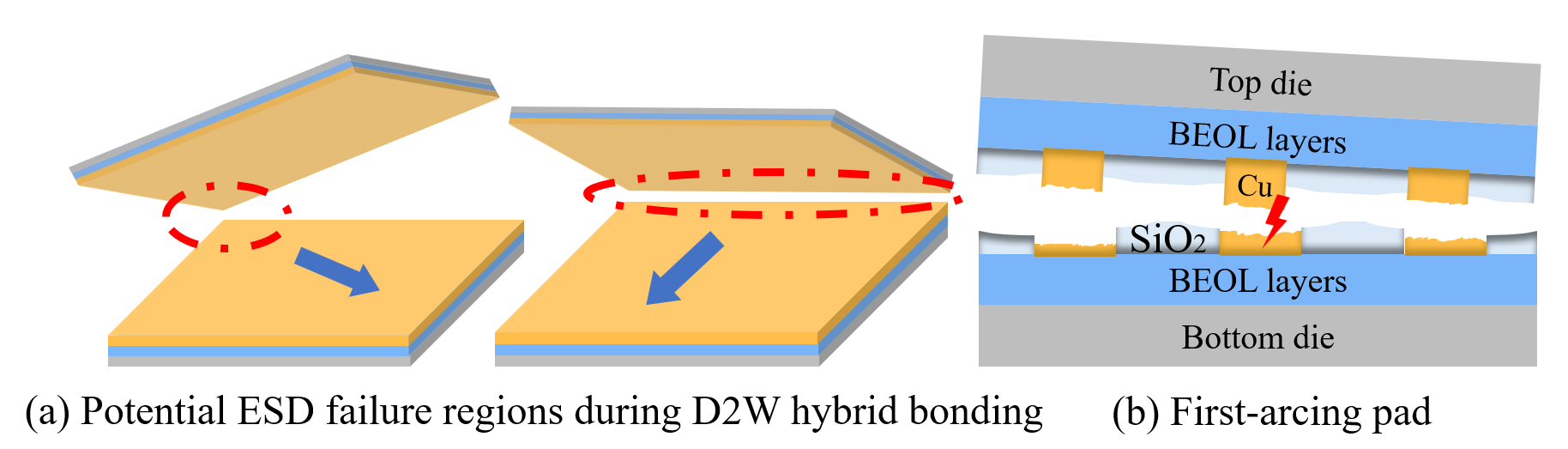}
    \Description{}
    \caption{\small ESD arcing failure mechanism.}
    \label{fig:first_touch}
\end{figure}

As shown in Fig.~\ref{fig:first_touch}, small die tilt within tool tolerances can induce corner- or edge-first contact in D2W and D2D bonding, thereby increasing ESD risk. By contrast, W2W bonding typically bows the wafer to enforce center-first contact, making ESD less critical in that configuration~\cite{tang2025}. We therefore focus on D2W bonding and develop a first-arcing ESD model to quantify risk and guide critical signal bumps toward lower-risk regions.


\subsubsection{ESD Modeling} \label{subsec:ESD Modeling}
To evaluate ESD failure probability, we estimate the probability that each pad serves as the first-arcing site under a Charged Device Model (CDM) charging condition. In our model, this is equivalent to identifying the pad with the minimum effective gap after incorporating both die tilt and Cu recess variation. For a pad at $(x,y)$, the top and bottom pad heights, $h_t$ and $h_b$, are modeled as Gaussian random variables to represent CMP-induced variation \cite{Kim2020,De2023}. Under a rigid-body rotation of the top die by small tilt angles $\alpha_x$ and $\alpha_y$ about a prescribed center, the resulting tilted top surface gives the local height gap $G(x,y)$ as \cite{Murray1994}:
\begin{equation}
G(x,y)= h_{t,\mathrm{ref}} - x\alpha_y + y\alpha_x - h_t(x,y) - h_{b,\mathrm{ref}} - h_b(x,y)
\label{eq:height_gap_calculation}
\end{equation}
where $h_{t,\mathrm{ref}}$ and $h_{b,\mathrm{ref}}$ are the top and bottom reference heights, respectively.
For a given breakdown voltage, the corresponding threshold gap is first determined from the modified Paschen curve. The first-arcing site is then taken as the pad with the minimum gap across the pad array after accounting for die tilt and Cu recess variation. ESD arcing is predicted when this minimum gap is smaller than the corresponding threshold.

To quantify the probability that a given pad becomes the first-arcing site under a fixed die tilt, we derive the distribution of $G(x,y)$. When $(\alpha_x,\alpha_y)$ is fixed, the tilt-dependent terms in Eq.~\ref{eq:height_gap_calculation} are deterministic, and the randomness in $G(x,y)$ arises only from top- and bottom-pad height variations. As a result, $G(x,y)$ is also Gaussian:
\begin{equation}
G(x,y)\sim \mathcal{N}\!\left(m(x,y),\sigma^2\right)
\label{eq:hgap_gaussian}
\end{equation}
where $m(x,y)=h_{t,\mathrm{ref}}-h_{b,\mathrm{ref}}-x\alpha_y+y\alpha_x-\mu_t-\mu_b$ and $\sigma^2=\sigma_t^2+\sigma_b^2$. Here, $\mu_t$ and $\mu_b$ denote the mean top and bottom pad heights, respectively, while $\sigma_t^2$ and $\sigma_b^2$ are their corresponding variances. Let $\Omega$ denote the set of all pad locations on the die. For a pad at $(x,y)\in\Omega$, the first-arcing event is defined as:
\begin{equation}
\mathcal{A}(x,y)=\Big\{\, G(x,y) < G(x',y'), \forall (x',y')\in\Omega,\ (x',y')\neq(x,y) \,\Big\}
\label{eq:first_contact_event}
\end{equation}
Accordingly, let $P_{\mathrm{first}}(x,y)$ denote the probability that pad $(x,y)$ is the first-arcing site, i.e., the probability of event $\mathcal{A}(x,y)$. Conditional on $G(x,y)=g$, pad $(x,y)$ is the first-arcing site if and only if every other pad has a gap larger than $g$. Therefore,
\begin{equation}
\begin{aligned}
P_{\mathrm{first}}(x,y)
=\int_{-\infty}^{\infty} f_{x,y}(g)
\prod_{\substack{(x',y')\in\Omega\\(x',y')\neq(x,y)}}
\Pr\!\big(G(x',y')>g\big)\,\mathrm{d}g
\end{aligned}
\label{eq:first_contact_integral}
\end{equation}
where $f_{x,y}(g)$ is the probability density function of $G(x,y)$.
Using the Gaussian model in Eq.~\eqref{eq:hgap_gaussian}, the above expression becomes:
\begin{equation}
\begin{aligned}
P_{\mathrm{first}}(x,y)
&=\int_{-\infty}^{\infty}
\frac{1}{\sigma}\phi\!\left(\frac{g-m(x,y)}{\sigma}\right) \\
&\quad \times
\prod_{\substack{(x',y')\in\Omega\\(x',y')\neq(x,y)}}
\left[
1-\Phi\!\left(\frac{g-m(x',y')}{\sigma}\right)
\right]\mathrm{d}g
\end{aligned}
\label{eq:first_contact_gaussian}
\end{equation}
where $\phi(\cdot)$ and $\Phi(\cdot)$ are the standard normal probability density function and cumulative distribution function, respectively.

In addition, ESD failures require a conductive path and depend on the maximum CDM voltage and die size. Since die size affects the effective capacitance and, consequently, the peak discharge current \cite{Lin2024}. The ESD peak current $I_{\mathrm{peak}}$ is calculated by Eq.~\ref{eq:Peak current formula} \cite{Industry2023},
\begin{equation}
    I_{peak}{\approx}m \cdot{\sqrt{A_{chiplet}\cdot V_{charging}}} 
    \label{eq:Peak current formula} 
\end{equation}
where $m$ is the calibration coefficient related to rise time, $A_{chiplet}$ is the chiplet area, and $V_{charging}$ is the voltage caused by the amount of charge accumulated during the bonding process \cite{Industry2023}. As variations in rise time across different peak current measurement methods may result in different failure distributions, the CDM-failure distribution $P(I;k,\lambda)$ is employed using Eq.~\ref{eq:ESD failure related to peak current} \cite{Weber2018}.
\begin{equation}
        P(I;k,\lambda) =1-e^{-(I_{peak}/\lambda)^k}
        \label{eq:ESD failure related to peak current} 
\end{equation} 
where \(k\) is a fitting coefficient, and \(\lambda\) denotes the breakdown-threshold parameter determined by the underlying chiplet device, assuming that the pad breakdown threshold can be approximated by a normal distribution \cite{Weber2018}. Therefore, the final probability of ESD failure for pad $(x,y)$ is given by the product of its possibility of being the first-arcing pad, $P_{\mathrm{first}}(x,y) $, and the CDM-failure probability $P(I;k,\lambda)$. The pad-level yield is:
\begin{equation}
        Y_{esd,pad}(x,y)=  1-P_{\mathrm{first}}(x,y) \cdot P(I;k,\lambda)
        \label{eq:ESD pad-level yield} 
\end{equation}

\subsubsection{ESD Simulation}
We use Monte Carlo simulation to derive die-level yield and evaluate I/O assignment. For each run (e.g., 10,000 samples), we randomly draw die tilt angles and Cu dishing from given distributions, identify the first-arcing pad, and determine die survival based on pad type (critical or redundant). If the first-arcing pad is critical, we sample a Bernoulli outcome using the CDM-failure probability $P(I;k,\lambda)$; otherwise, the die is considered to survive.

\subsection{Mechanical-Stress-Induced Failure} \label{subsec:key_factors_for_layout_dependent_yield_in_hybrid_bonding-mechanical_failure_probability}

\begin{figure}[t]
    \centering
    \includegraphics[width=1\columnwidth]{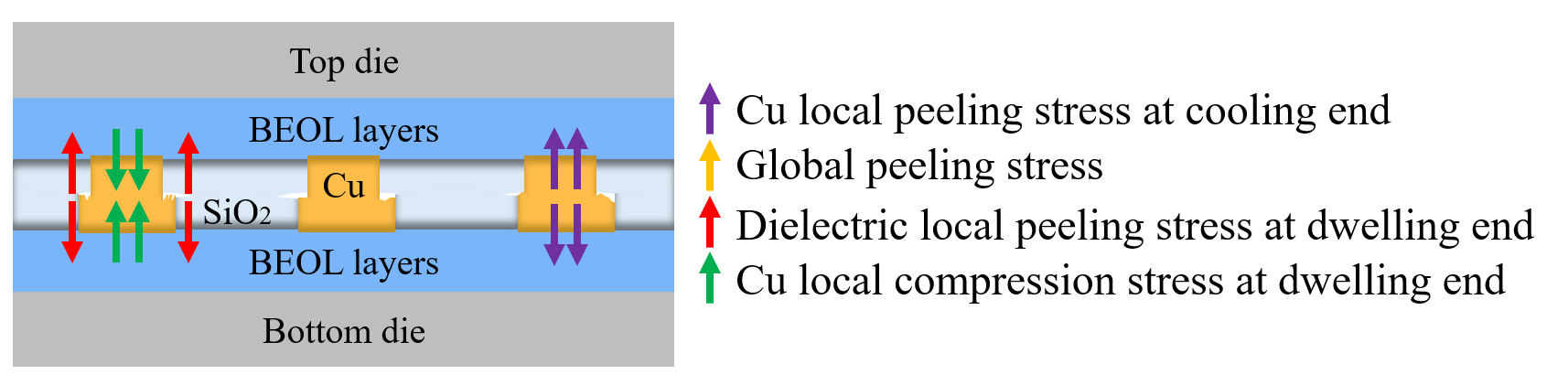}
    \vspace{-20pt}
    \caption{\small Mechanical failure mechanism.}
    \label{fig:mech}
    \vspace{-10pt}
\end{figure}

Mechanical stress arises from CTE mismatch among the materials \cite{Ji2019}. 
During annealing, peeling stress may develop at either the Cu-Cu interface or the dielectric interface, potentially leading to Cu open or interfacial delamination failures, as illustrated in Fig.~\ref{fig:mech}. 

\subsubsection{Peeling Stress Model}
\label{subsubsec:local_peeling_stress}
To quantify pad-level debonding, we model peeling stress at the dielectric interface during heating/dwell and at the Cu interface during cool-down. For a pad array with pitch $p$ and Cu pad diameter $d$, the unit-cell, Cu, and dielectric areas are $A_{\mathrm{cell}}=p^2$, $A_{\mathrm{Cu}}=\pi d^2/4$, and $A_{\mathrm{ox}}=A_{\mathrm{cell}}-A_{\mathrm{Cu}}$, respectively.
The thermally induced mismatch stress between Cu and SiO$_2$ is \cite{vinci1996mechanical}:
\begin{equation}
\sigma_t
=
\frac{E_{\mathrm{Cu}}}{1-\nu_{\mathrm{Cu}}}
\left( \alpha_{\mathrm{Cu}} - \alpha_{\mathrm{ox}} \right)\Delta T
\label{eq:local_sigma_t}
\end{equation}
where $E_{\mathrm{Cu}}$ and $\nu_{\mathrm{Cu}}$ are the Young's modulus and Poisson's ratio of Cu, $\alpha_{\mathrm{Cu}}$ and $\alpha_{\mathrm{ox}}$ are the thermal expansion coefficients of Cu and oxide, and $\Delta T$ is the temperature excursion.
During heating, the mismatch stress is decomposed into elastic and plastic parts limited by the Cu yield stress $\sigma_y$ \cite{Ji2019,roylance2001stress}, giving:
\begin{equation}
\delta_{\mathrm{heat}}
=
\frac{4\nu_{\mathrm{Cu}}}{E_{\mathrm{Cu}}}
\left(
C_{h,e}\sigma_{e,h}
+
C_{h,p}\sigma_{p,h}
\right)
\label{eq:local_delta_heat}
\end{equation}
where $\sigma_{e,h}=\min(\sigma_t,\sigma_y)$, $\sigma_{p,h}=\max(\sigma_t-\sigma_y,0)$, and $C_{h,e}$ and $C_{h,p}$ are fitting coefficients. To account for dishing-induced contact degradation \cite{alamos2022rough}, we define:
\begin{equation}
\phi(D)=
\begin{cases}
1, & D \le 0 \\[3pt]
\mathrm{clip}\!\left[\left(\dfrac{\delta_{\mathrm{heat}}-2D}{2D}\right)^{\eta_\phi},\,0,\,1\right], & D>0
\end{cases}
\label{eq:local_phi}
\end{equation}
where $D$ is the local dishing depth and $\eta_\phi$ is a fitting exponent. The dielectric-side peeling stress is then:
\begin{equation}
\sigma_{\mathrm{peel}}^{\mathrm{SiO_2}}
=
\frac{2E_{\mathrm{Cu}}}{L_n(1-\nu_{\mathrm{Cu}})}
(\delta_{\mathrm{heat}}-2D)\,
\frac{\phi(D)\,A_{\mathrm{Cu}}}{A_{\mathrm{ox}}}
\label{eq:local_sigma_sio2}
\end{equation}
where $L_n$ is the characteristic normal transfer length \cite{ciavarella2019role}.
During cool-down, the same framework is used with a reduced effective yield stress $(1-\beta_B)\sigma_y$ to account for reverse yielding, where $\beta_B$ is the Bauschinger coefficient \cite{demir2010}. The corresponding opening displacement is:
\begin{equation}
\delta_{\mathrm{cool}}
=
\frac{4\nu_{\mathrm{Cu}}}{E_{\mathrm{Cu}}}
\left(
C_{c,e}\sigma_{e,c}
+
C_{c,p}\sigma_{p,c}
\right)
\label{eq:local_delta_cool}
\end{equation}
where $\sigma_{e,c}=\min(\sigma_t,(1-\beta_B)\sigma_y)$, $\sigma_{p,c}=\max(\sigma_t-(1-\beta_B)\sigma_y,0)$, and $C_{c,e}$ and $C_{c,p}$ are fitting coefficients. The Cu-side peeling stress is:
\begin{equation}
\sigma_{\mathrm{peel}}^{\mathrm{Cu}}
=
\frac{2E_{\mathrm{Cu}}}{L_n(1-\nu_{\mathrm{Cu}})}
(\delta_{\mathrm{cool}}-\delta_{\mathrm{heat}}+2D)\,
\phi(D)^{-m}
\left(
\frac{A_{\mathrm{cell}}}{A_{\mathrm{Cu}}}
\right)^n
\label{eq:local_sigma_cu}
\end{equation}
where $m$ and $n$ are fitting exponents. Here, $\phi(D)^{-m}$ captures stress amplification due to contact degradation, while $(A_{\mathrm{cell}}/A_{\mathrm{Cu}})^n$ accounts for the effect of Cu area fraction: a smaller bonded Cu region within the unit cell leads to higher local Cu-side peeling stress \cite{persson2006contact}.

\subsubsection{Cu Recess Yield Model}

To prevent dielectric delamination and Cu debonding during annealing, the local annealing-induced stresses must remain below the tolerable limit $\sigma_{peel,tol}$ determined by interface material properties.
The pad survival condition is given by Eq.~\ref{eq:stress_pad_survival_conditions}.
\begin{equation}
    \sigma^{SiO_2}_{peel,max}<\sigma^{SiO_2}_{tol},\qquad \sigma^{Cu}_{peel,max}<\sigma^{Cu}_{peel,tol}
    \label{eq:stress_pad_survival_conditions}
\end{equation}
The peeling-stress condition can be expressed as constraints on Cu dishing. From the dielectric and Cu peeling stresses, we derive upper and lower bounds $\zeta_+$ and $\zeta_-$ on the sum of the top and bottom Cu pad heights ($h\sim\mathcal{N}(\mu_h,\sigma_h)$), where $\zeta_+\le0$ prevents Cu protrusion for low-temperature bonding and $\zeta_-$ ensures sufficient Cu strain for contact during heating and dwelling. The resulting mechanical pad-level yield is given by Eq.~\ref{eq:stress_pad_yield} \cite{chen2025}.
\begin{equation}
    Y_{mech,pad}=\frac{1}{\sqrt{2\pi\sigma_h^2}}\int_{\zeta_-}^{\zeta_+}e^{-\frac{(h-\mu_h)^2}{2\sigma_h^2}}\textrm{d}h.
    \label{eq:stress_pad_yield}
\end{equation}
In addition, the proposed model captures the impact of initial warpage on the overall die bonding yield. However, as warpage tends to affect the die at a global level rather than individual pads, it offers limited insights for I/O placement optimization and is thus not elaborated further.
\section{I/O Planning for Location-Dependent Yield Factors} \label{sec:methodology}

\begin{figure}[b]
    \centering
    \vspace{-10pt}
    \includegraphics[width=0.9\columnwidth]{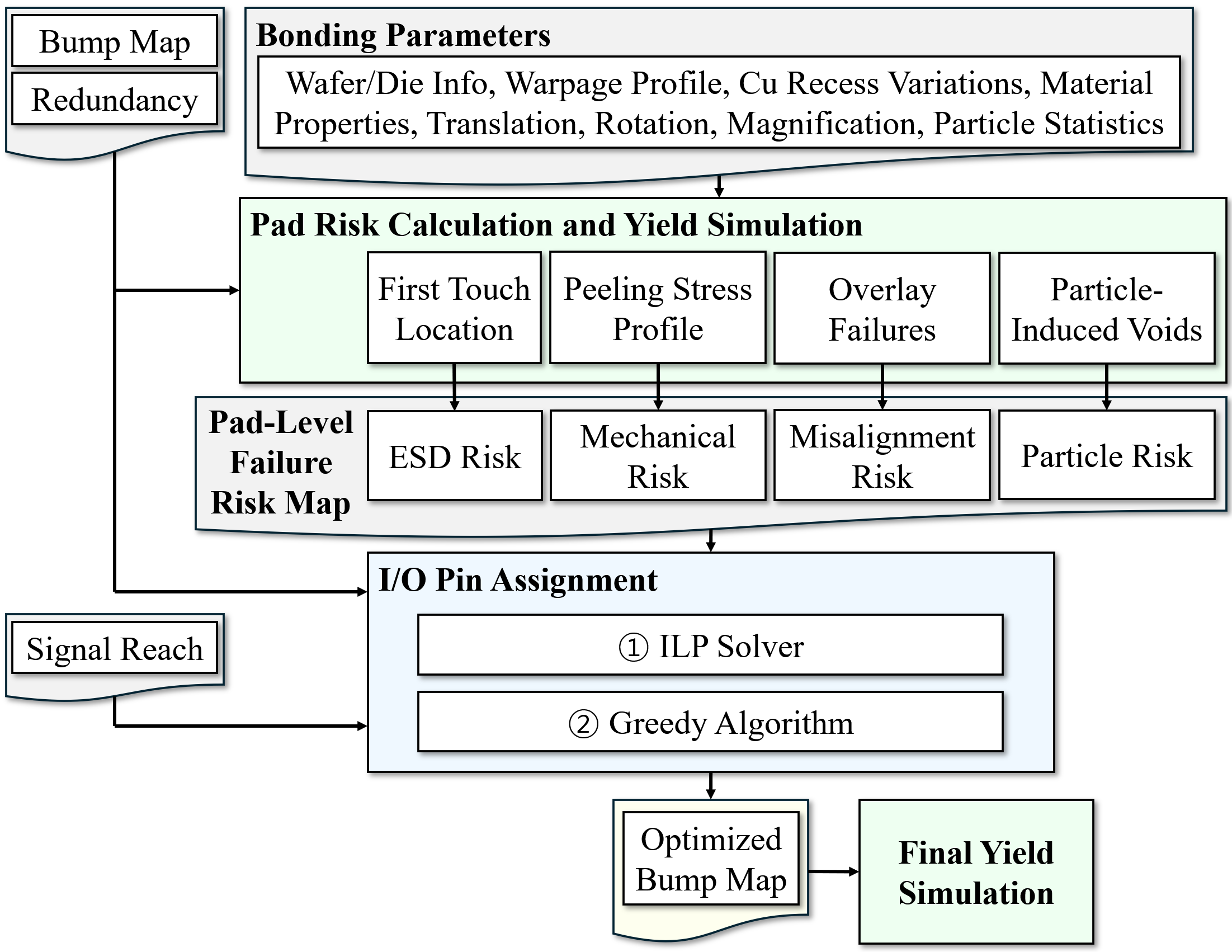}
    \caption{\small Overall flow of layout-aware I/O placement optimization.}
    \Description{}
    \label{fig:flow}
\end{figure} 

As shown in Fig.~\ref{fig:flow}, we first build a layout-aware yield model to estimate bonding failure probabilities, represented as pad-level failure risk maps, which are described in Section~\ref{sec:key_factors_for_layout_dependent_yield_in_hybrid_bonding}. These probabilities are then used to guide I/O pin assignment. Specifically, pad-level risk maps are computed for each factor—ESD, mechanical stress, misalignment, and particle contamination. The optimization process considers all these maps simultaneously to place I/O pins such that the total failure probability across the given layout is minimized. To achieve this, we propose the following I/O optimization methods.
\par

\subsection{I/O Optimization Flow} \label{subsec:methodology-io_optimization_flow}

We explored multiple I/O optimization methods. Our main approach was a greedy algorithm, and we formulated an Integer Linear Programming (ILP) model specifically to benchmark the performance of the greedy method. Using an objective function based on independent pad failures, we observed that the greedy solution closely matched the ILP results, likely because the problem size limits the solution space, suggesting that the greedy approach is sufficiently accurate, as illustrated in Figure~\ref{fig:runtime_scaling}. Given the comparable solution quality and the substantial runtime advantage, we found that the greedy algorithm offers a practical and efficient choice for our I/O optimization problem. \par

We always evaluate using the full yield model regardless of the optimization method or objective function. To address scalability, we use k-means clustering~\cite{MacQueen1967} to cluster bumps and divide the bump map into subproblems for separate optimization. This is especially important for ILP, whose runtime grows super-linearly with problem size.\par

\subsubsection{Bump Failures Objective Function}

The inputs to the optimization flow include: a bump map mapping signals to pads, a risk map with the four failure factors considered, a criticality file defining redundancy robustness against ESD and mechanical failures, and a reach-constraint file ensuring signals are assigned to bumps within a specified distance of a given edge.\par

The objective is built from pad risk and a criticality value derived from the redundancy scheme. Eq. \ref{eq:criticality} shows the criticality computation, where $C$ is criticality, $N_{RG}$ is the number of pads in the redundancy group, and $N_{TF}$ is the number of tolerated failures.
\begin{equation}
    C = (N_{RG}-N_{TF})/N_{RG}
    \label{eq:criticality}
\end{equation}

We consider four failure mechanisms independently: ESD, particle-induced voids, overlay errors, and excessive mechanical stress. Depending on the redundancy scheme, tolerated failures for ESD can differ from the other three, so we calculate two criticality values per signal. For 1-to-1 signal-to-pad assignments, tolerated failures are 0 and criticality is 1. With two redundant pads where only one must function, criticality is 0.5. Schemes where several pads share a pad for repairability yield a criticality between 1 and 0.5. Power and ground pins are numerous and over-provisioned, thus having very low criticality.\par

For $n$ pads, the objective ($S$) of the bump map to minimize is shown in Eq. \ref{eq:uncorrelated_objective}. $P_{ESD,i}$ is the ESD failure probability for pad $i$, and $C_{ESD,i}$ is the criticality of its assigned signal. Other failure probabilities and criticalities use subscripts for the mechanisms: $M$ for mechanical, $O$ for overlay, and $P$ for particle-void failures.
\begin{equation}
    S = \sum_{i=0}^n{P_{ESD,i}C_{ESD,i}+(P_{M,i}+P_{O,i}+P_{P,i})C_{M,i}}
    \label{eq:uncorrelated_objective}
\end{equation}

\subsubsection{ILP Method}

Hard constraints ensure each signal is assigned to one location and each location hosts one signal, while optional reach constraints limit bumps to specified die-edge bounds. SUM constraints can restrict the combined distance of two signals from their edges, which is useful for connecting to a copy on another die. The objective minimizes total weighted risk, summing the probabilities multiplied by their criticalities. The ILP is solved with PuLP \cite{pulp} in a single pass. For the ILP, the objective in Eq.~\ref{eq:uncorrelated_objective} is expressed via an assignment matrix, pad-risk vectors, and signal-criticality vectors.\par

For the ILP, we use binary assignment variables $x_{ij}$ with a weighted risk objective. The variables named $C$ and $R$ stand for criticality and risk, respectively. The subscripts $E$, $O$, $P$, and $M$ stand for ESD, overlay, particle, and mechanical effects respectively.\par

\begin{equation}
    \min \sum_{i=0}^{n-1}\sum_{j=0}^{n-1} x_{ij}
    \Big(C_{E,i} R_{E,j} + C_{M,i} R_{O,j} + C_{M,i} R_{P,j} + C_{M,i} R_{M,j}\Big)
\end{equation}
subject to one-to-one assignment:
\begin{equation}
    \sum_{j=0}^{n-1} x_{ij}=1\ \forall \ i,
    \qquad
    \sum_{i=0}^{n-1} x_{ij}=1\ \forall \ j.
\end{equation}
Optional reach, anchor, and SUM constraints are added per bump when provided.


\begin{figure} [b]
    \centering
    \includegraphics[width=1.0\linewidth]{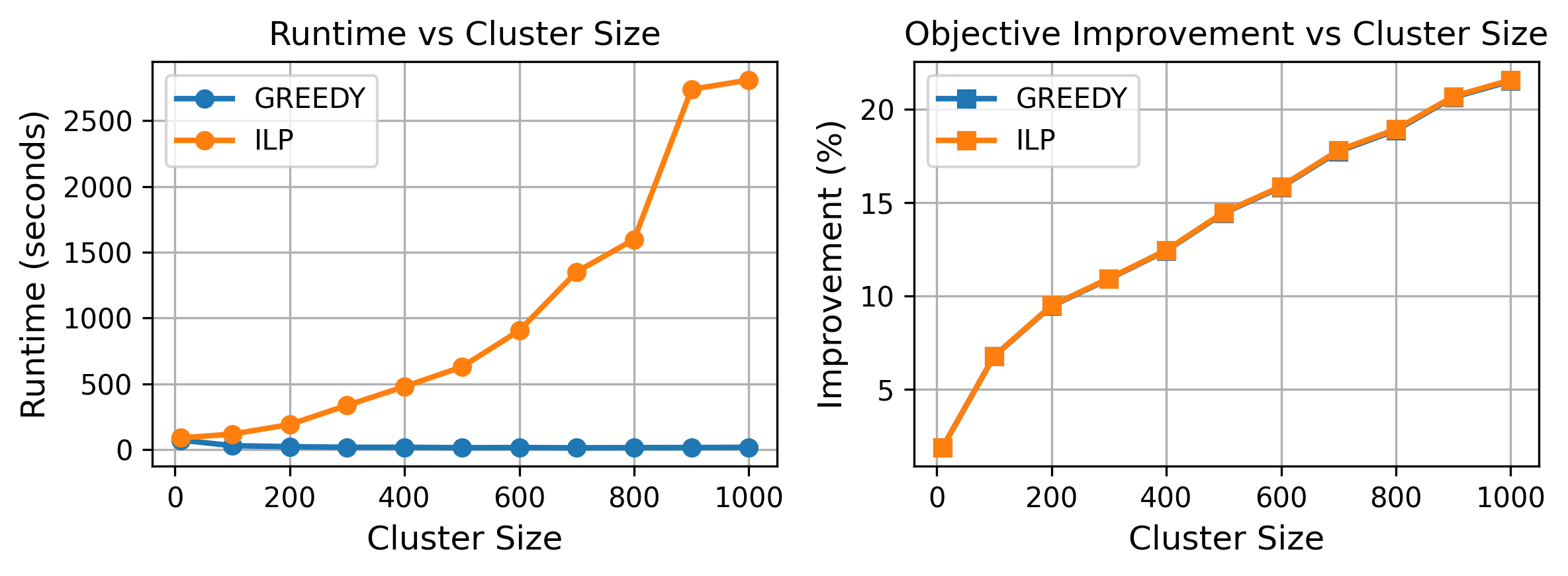}
    \Description{}
    \caption{Runtime and solution quality scaling for cluster sizes for ILP and greedy methods.}
    \label{fig:runtime_scaling}
\end{figure}

\subsubsection{Greedy Method}


We assume an initial placement given by the input bump map and iteratively swap bump assignments to improve the objective function. For the objective, we exploit the uncoupled pad contributions, making runtime scale linearly with the number of required swaps. Within each window, the pad with the highest contribution is swapped with the one with the lowest, respecting I/O location constraints. Swaps continue until no further improvement is possible, and if multiple swaps yield the same gain, the one with the shortest distance is chosen.\par

For the greedy algorithm, we follow Algorithm \ref{alg:greedy-place-io-simplified}.
\begin{algorithm}[h]
    \small
    \caption{Greedy-Place I/O Assignment}
    \label{alg:greedy-place-io-simplified}
    \begin{algorithmic}[1]
    \Require Bump map $B$, risk map $R$, criticality $C$, constraints $\mathcal{Q}$
    \State Initialize available locations $A$ and assignment map $\Pi$.
    \State Bin bumps: signals bins by criticality, power/ground, dummy
    \For{signal bins in critical-first order}
        \State Place standalone signals using best valid location.
        \State Place redundancy groups with risk-aware spacing.
    \EndFor
    \State Fill remaining spots with power/ground and dummy pads.
    \State Verify all signal slots are assigned and total assignment is complete.
    \State Write bump map file with new assignments.
    \State \Return optimized bump map
    \end{algorithmic}
\end{algorithm}
Fig.~\ref{fig:runtime_scaling} shows the runtime and yield improvement of the greedy and ILP algorithms as a function of cluster size, where cluster size refers to the number of bumps in each window. Note that the yield improvement values for the greedy and ILP algorithms are very similar, causing the two curves to overlap in the figure. \par

We emphasize that our models apply to both 2.5D and 3D integration. In 2.5D, inter-die connectivity occurs via lateral interposer routing, captured in the ILP with reach constraints limiting feasible I/O connections. In 3D, signals connect through vertical micro-bumps, determined by functional block placement. Since we assume bump locations are fixed, 3D vertical connectivity adds no extra constraints. Conceptually, this redefines reach constraints in terms of anchor points, enabling generalization from 2.5D to 3D.\par


\section{Experiment} \label{sec:experimental_results}
\begin{table}[b]
\centering
\small
\caption{Baseline process parameters used for all benchmarks.}
\label{tab:shared_process_parameters}
\begin{threeparttable}
\setlength{\tabcolsep}{4pt}
\begin{tabular}{p{5.0cm} p{2.6cm}}
\toprule
\textbf{Variable} & \textbf{Value} \\
\midrule
System rotation & \SI{6}{\micro\radian} (\SI{2}{\micro\radian})\tnote{*}\ \ \cite{Sano2025}\tnote{\dag} \\
Particle defect density $D_0/D_1$ & 0.2 / 2~\si{\centi\meter^{-2}} \cite{Dylan2024} \\
Top/Bottom pad dishing & \SI{4}{\nano\meter} (\SI{1}{\nano\meter})\tnote{*}\ \ \cite{kim2020novel}\\
ESD voltage $V_{charging}$ & \SI{5}{\volt} \cite{ESD_industry}\\
Die tilt during bonding & 0 (\SI{1e-5}{\degree})\tnote{*} \\
\bottomrule
\end{tabular}
\begin{tablenotes}
\item[*] Mean (Standard Deviation)
\item[\dag] Die-level parameters are scaled from wafer-level parameters according to die and wafer size differences.
\end{tablenotes}
\end{threeparttable}
\end{table}
\begin{figure}[b]
    \centering
    \includegraphics[width=1.0\linewidth]{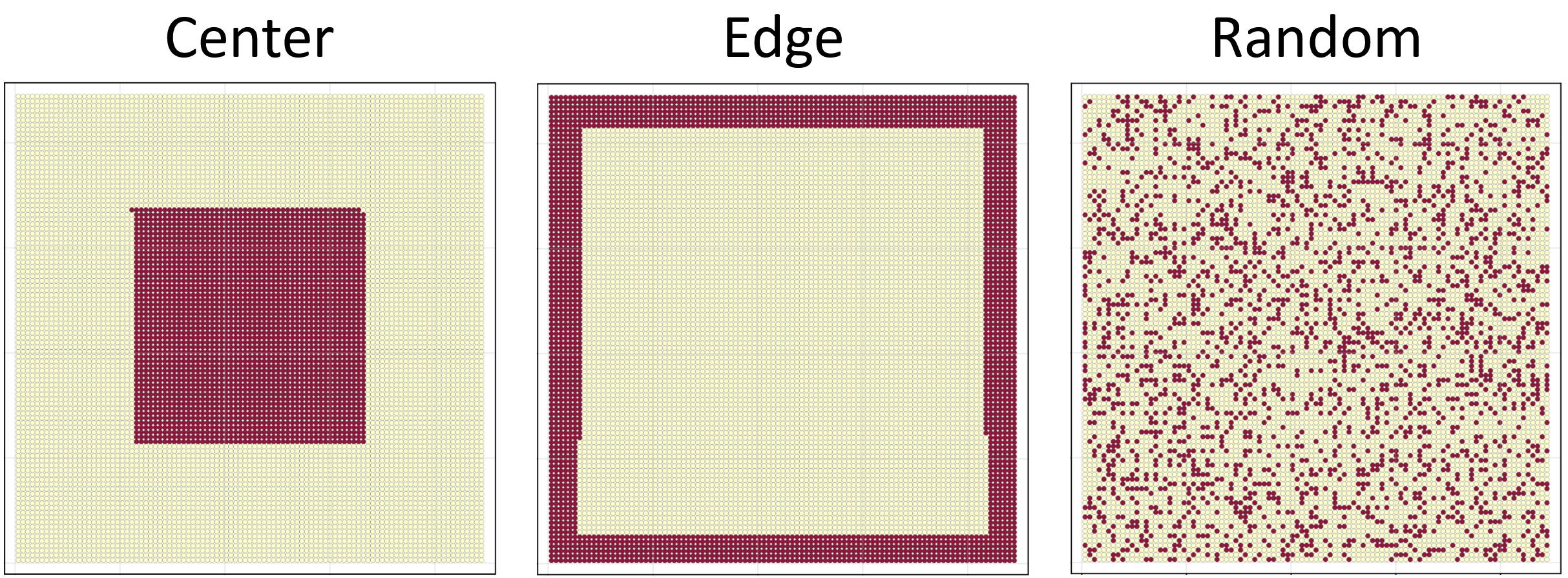}
    \caption{Examples of default placements.}
    \label{fig:default_placements}
\end{figure}
\subsection{Experimental Setup}
This section presents the results of running the models individually and using our I/O planning tool. 
The benchmark set used to evaluate and demonstrate the effectiveness of our tool includes both real-world and synthetic designs. 
For real-world evaluation, we use bump maps defined in the JEDEC HBM4 standard~\cite{JEDEC_HBM4}, including HBM footprint A (HBM FP-A) and B (HBM FP-B) with a pitch of \SI{45}{\micro\meter}. Additionally, two synthetic benchmarks, Design 1 and Design 2, with pitches of \SI{5}{\micro\meter} and \SI{10}{\micro\meter}, respectively, are constructed in the 3Dblox format to explore different chiplet organizations~\cite{chang20243dblox}.
Table \ref{tab:shared_process_parameters} summarizes the shared baseline process parameters adopted for yield modeling and simulation across all benchmarks. 
Each benchmark is evaluated under multiple layout configurations. 
We further examine placement layouts, as shown in Fig. \ref{fig:default_placements}, including Center I/O, Edge I/O, Random I/O, and Original. In Center I/O, bump types mentioned above are assigned in order from the die center outward, whereas in Edge I/O they are assigned from the die boundary inward; Random I/O denotes random assignment, and Original preserves the initial bump arrangement. Since Design 1 and Design 2 contain multiple chiplets, 50\% of the signal bumps are assigned to serve inter-chiplet communication, thereby introducing a reach constraint in the I/O assignment optimization.

\begin{figure}[t]
    \centering
    \begin{subfigure}[b]{0.49\linewidth}
        \centering
        \includegraphics[width=\linewidth]{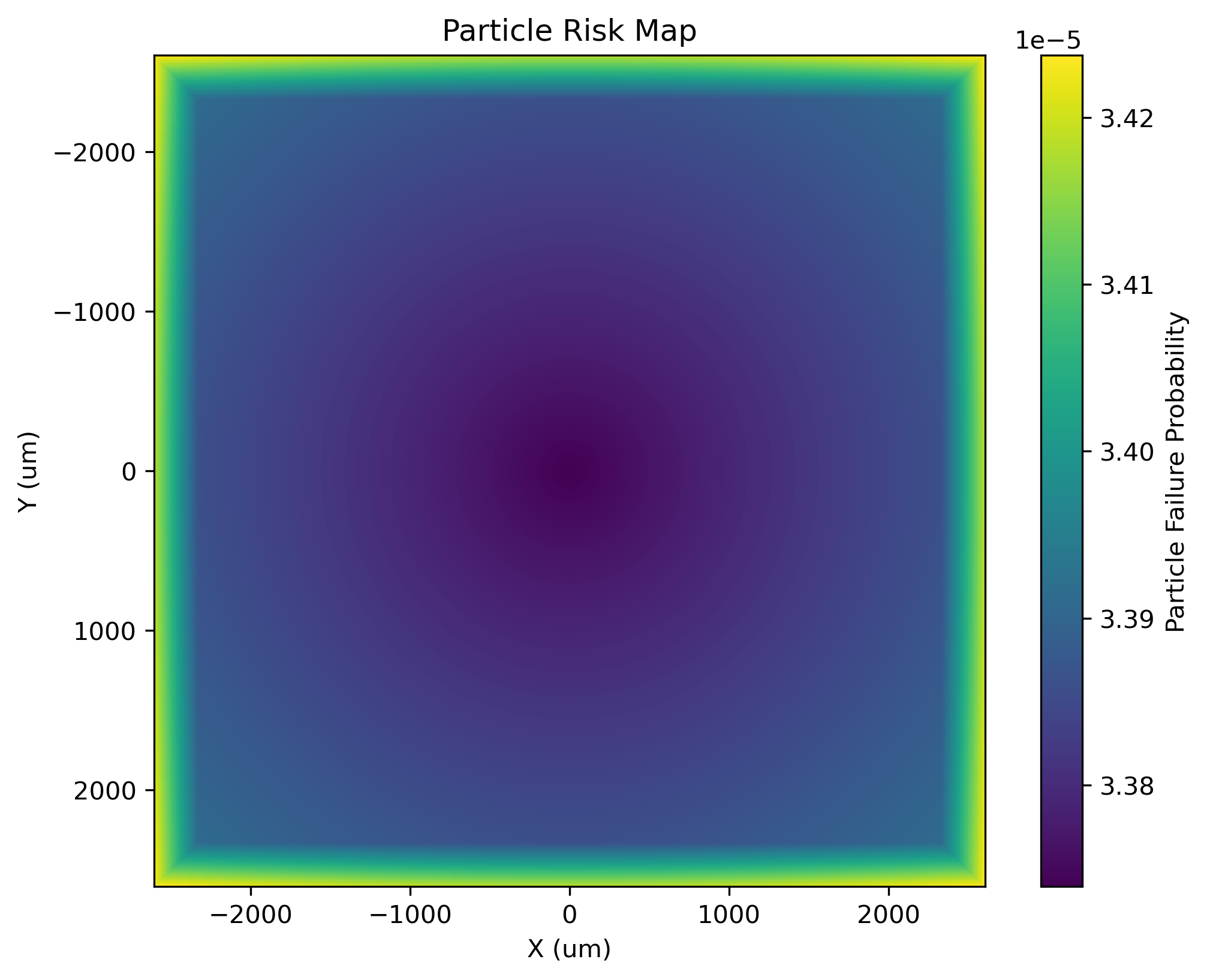}
        \Description{}
        \caption{Pad defect risk distribution}
        \label{fig:particle_pad_risk}
    \end{subfigure}
    \begin{subfigure}[b]{0.49\linewidth}
        \centering
        \includegraphics[width=\linewidth]{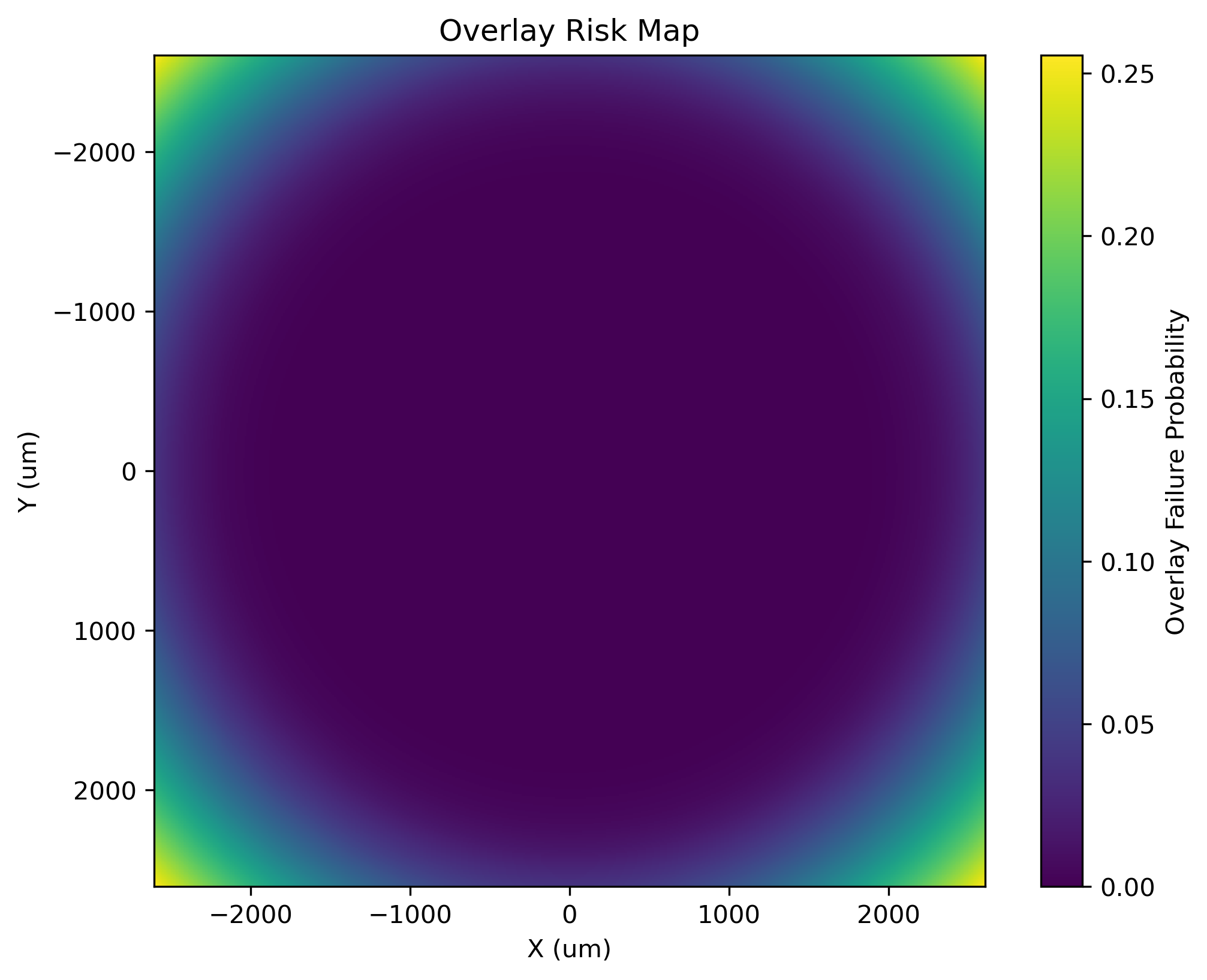}
        \Description{}
        \caption{Pad overlay risk distribution}
        \label{fig:overlay_pad_risk}
    \end{subfigure}
    \begin{subfigure}[b]{0.49\linewidth}
        \centering
        \includegraphics[width=\linewidth]{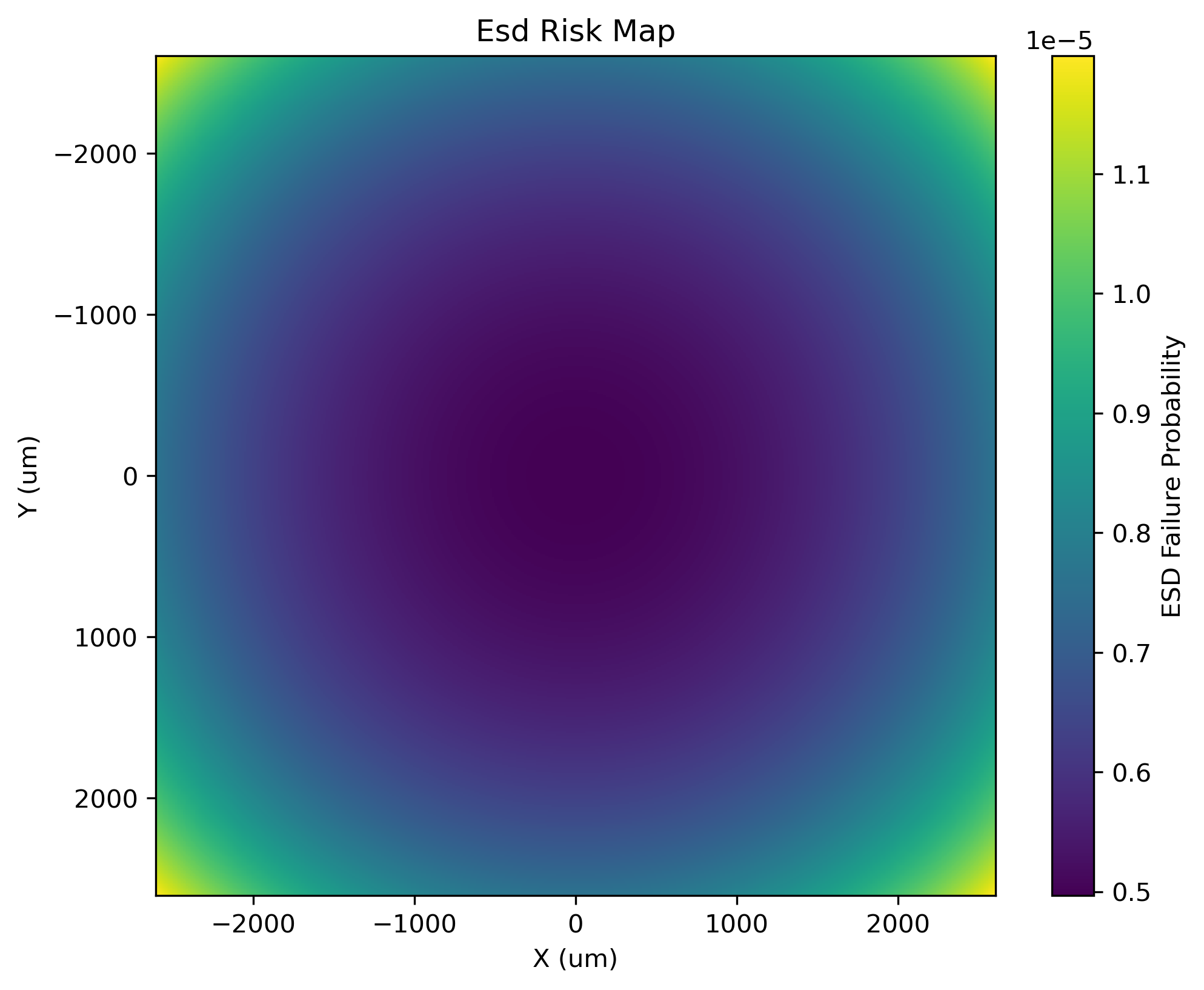}
        \Description{}
        \caption{Pad first-arcing probability}
        \label{fig:esd_pad_risk}
    \end{subfigure}
    \begin{subfigure}[b]{0.49\linewidth}
        \centering
        \includegraphics[width=\linewidth]{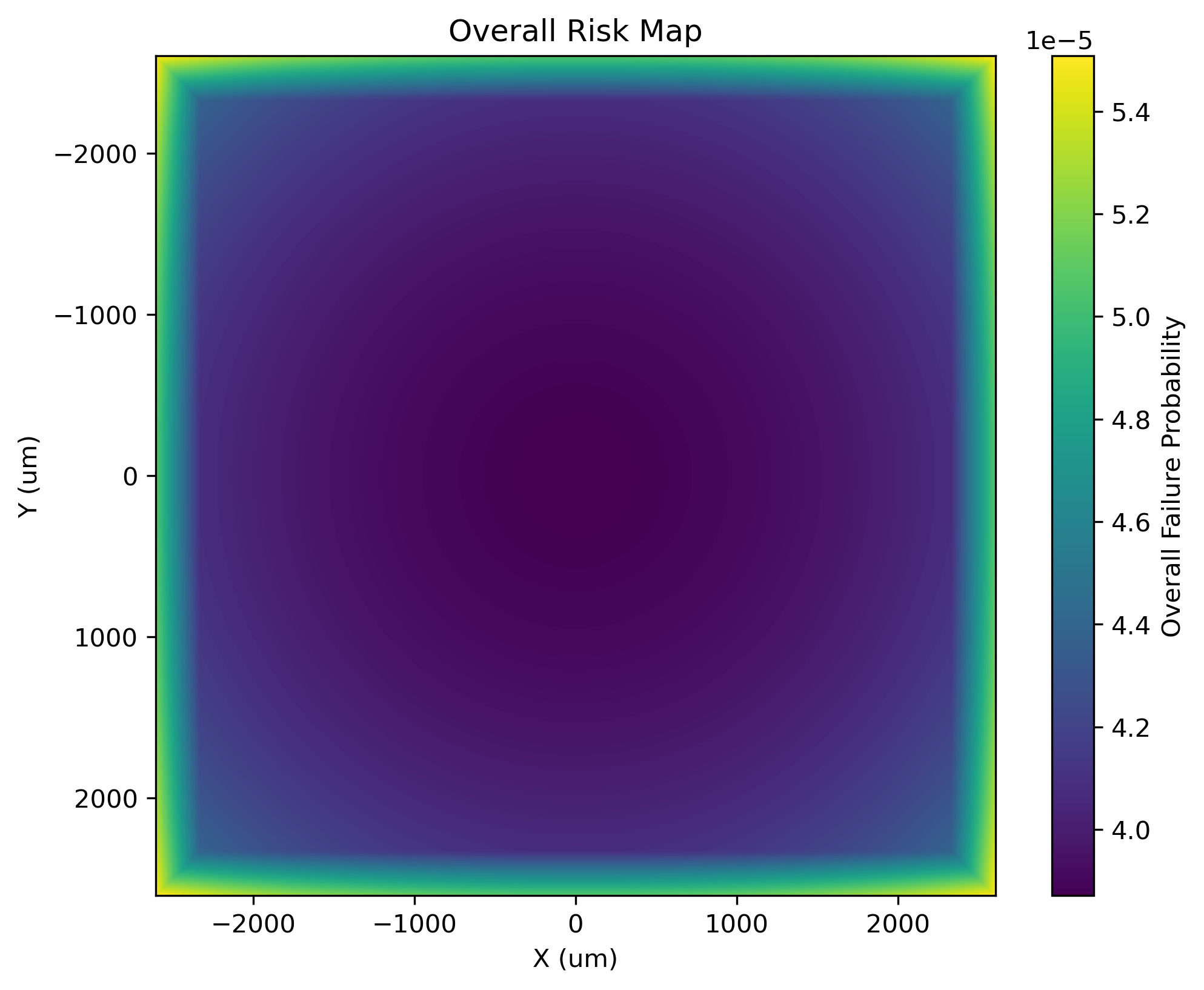}
        \Description{}
        \caption{Pad overall risk distribution}
        \label{fig:Overall_Risk_Distribution}
    \end{subfigure}
    
    \caption{Example of pad risk distributions of a 5.3x5.3 mm die.}
    \label{fig:combined_risks}
\end{figure}

We calculate pad-level yield for failures induced by overlay errors as described in YAP~\cite{chen2025}. 
Fig.~\ref{fig:particle_pad_risk} and Fig.~\ref{fig:overlay_pad_risk} depict how defect-induced and overlay-induced pad-level risk vary spatially across the die under a pessimistic configuration. Both exhibit a center-low, edge-high pattern due to the dominance of radial components in overlay errors and the void formation mechanism~\cite{Nagano2022}. 
For Fig.~\ref{fig:particle_pad_risk}, the elevated risk near the die edge is mainly attributed to singulation-related debris or contamination introduced in D2W hybrid bonding. For Fig.~\ref{fig:overlay_pad_risk}, the edge-high trend is dominated by the radial component of overlay errors. Modeling and simulation results of other failure mechanisms are discussed below.
Modeling and simulation results of other failure mechanisms are discussed below. 

\subsection{Yield Modeling and Simulation Results}
\subsubsection{Particle Contamination}
\begin{figure}[t]
    \centering
    \includegraphics[width=1.0\linewidth]{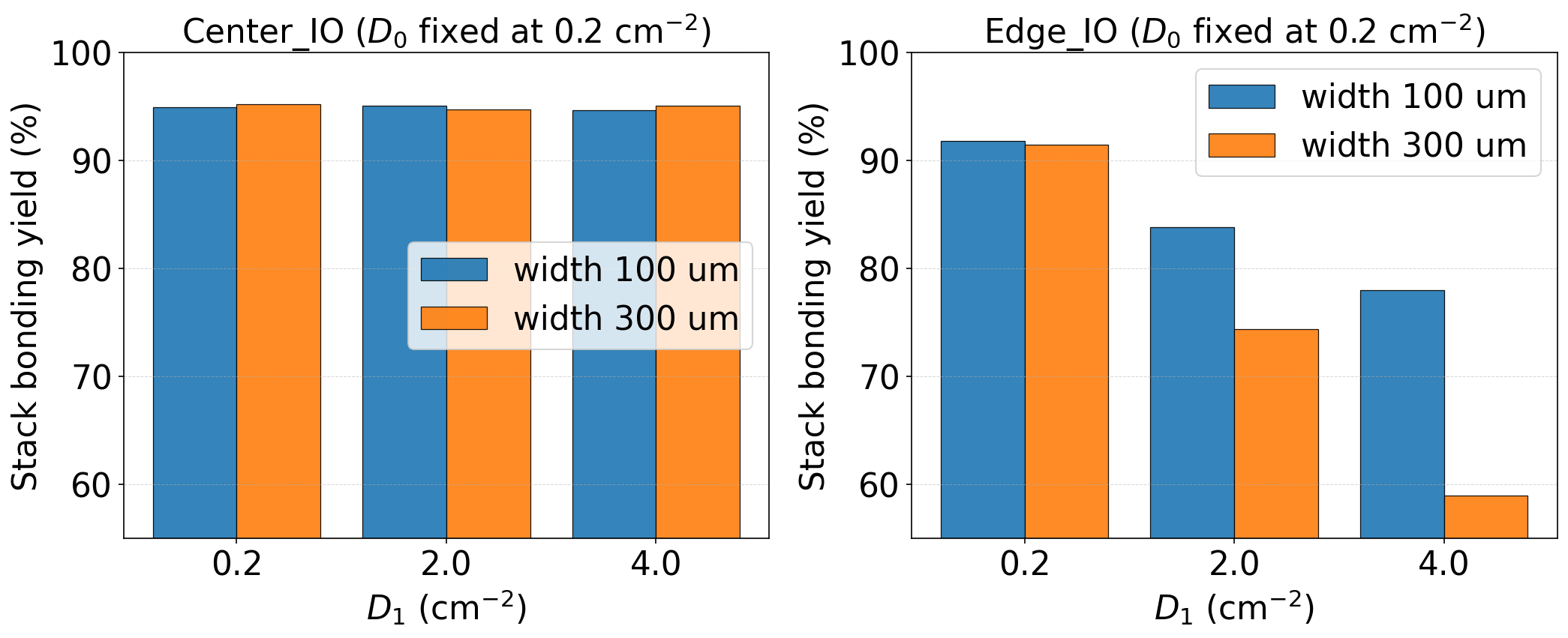}
    \caption{Sensitivity of particle yield to edge particle density and edge-effected width for different I/O placements in Design 2.}
    \label{fig:particle_sensitivity_check}
\end{figure}

To study the effect of particle contamination, we use Design 2 under its baseline configuration, and vary the edge particle density $D_1$ (0.2, 2.0, \SI{4.0}{\centi\meter^{-2}}),  and the edge-affected width $w$ (100, \SI{300}{\micro\meter}) while fixing $D_0$ at \SI{0.2}{\centi\meter^{-2}} to emulate different severities of dicing-induced edge contamination \cite{jeremy2022, Dylan2024}. 
While exact $D_1$ values for specific dicing methods are unavailable in the literature, the framework can still be applied to analyze the impact of different dicing methods.
As shown in Fig. ~\ref{fig:particle_sensitivity_check}, Center I/O is relatively insensitive to $D_1$ and $w$ because the critical signal bumps are concentrated near the die center and are less affected by edge contamination. By contrast, Edge I/O is highly sensitive to both parameters, since the signal bumps are placed close to the diced boundary where debris-induced contamination is more severe. This result suggests that Center I/O is more tolerant of dicing methods with higher edge contamination, whereas cleaner processes such as stealth dicing or plasma dicing are particularly important for chiplet designs that place signal bumps near the die edge.

\subsubsection{ESD-Induced Failures}
\begin{figure}[b]
    \centering
    \includegraphics[width=1\columnwidth]{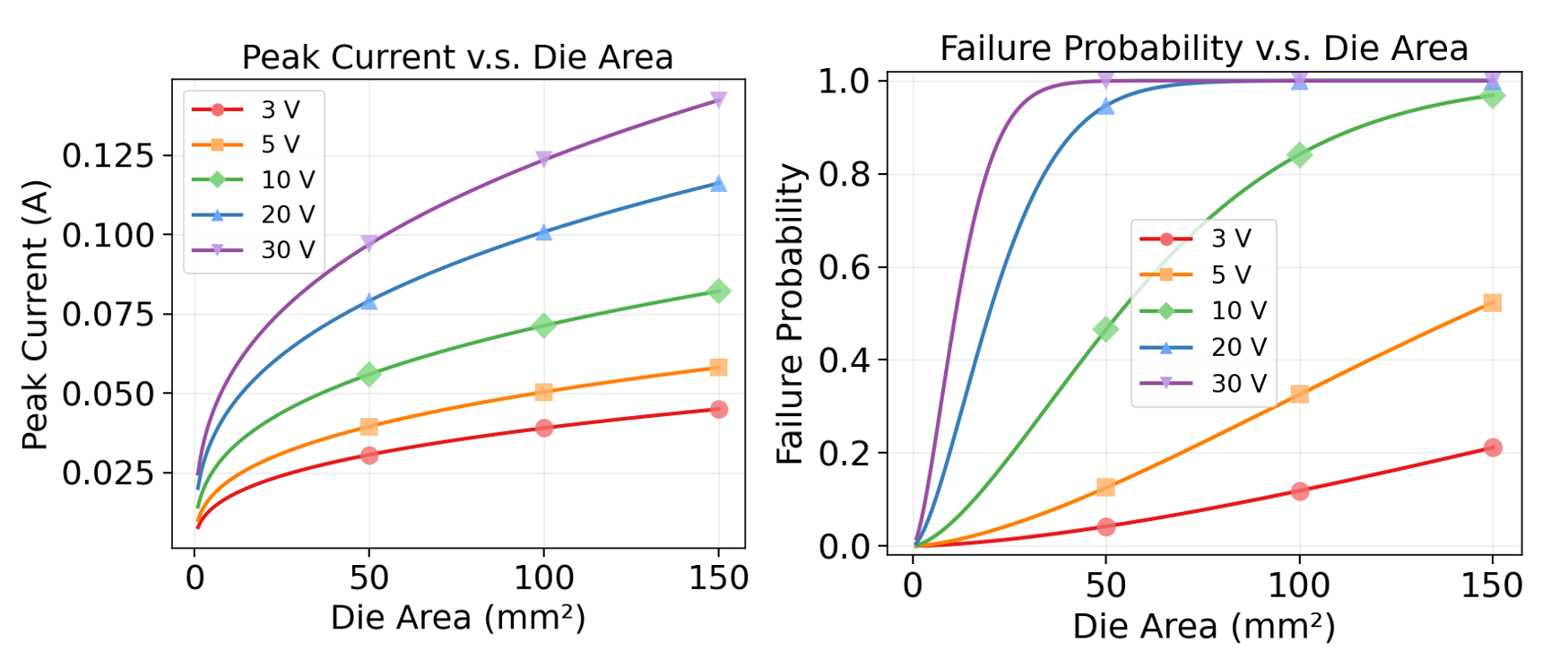}
    \Description{}
    \caption{\small The impact of die size on ESD failure: (a) peak current $I_{peak}$ versus die area for various CDM voltages; (b) ESD failure probability $p(I;k,\lambda)$ versus die area for various voltages ($k=4.45,\lambda=0.06$).}
    \label{fig:ESD_failure}
\end{figure}
\begin{figure}[b]
    \centering
    \includegraphics[width=1.0\linewidth]{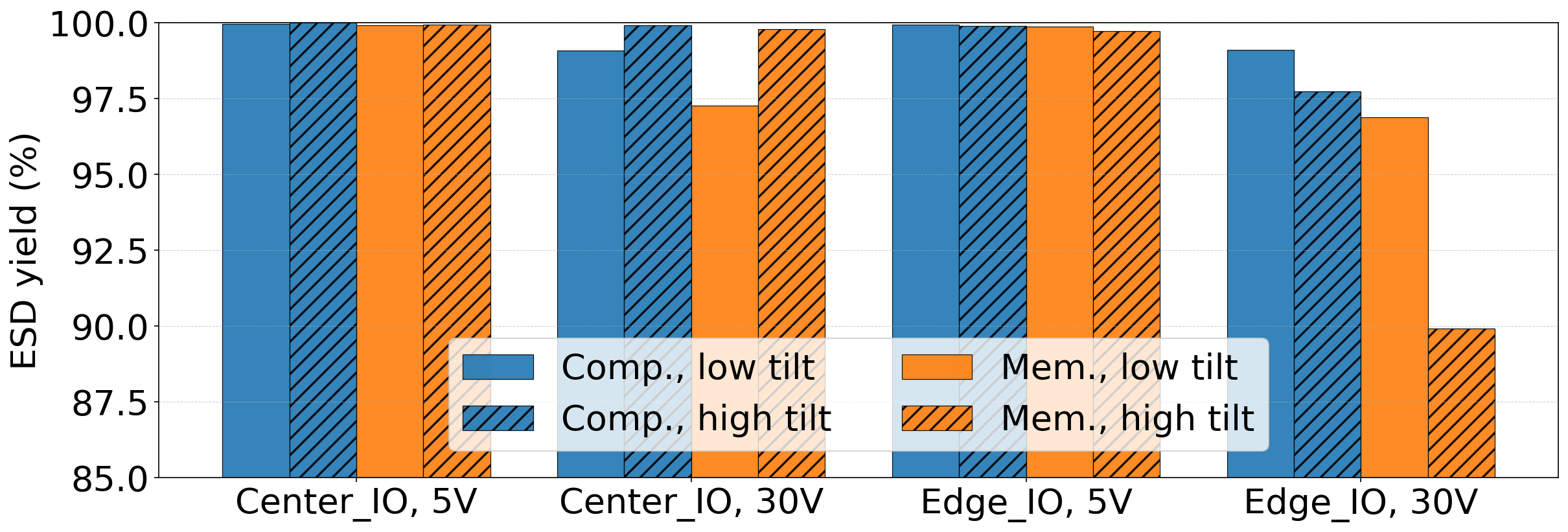}
    \caption{Sensitivity of ESD yield to die tilt and CDM voltage control for different chiplet sizes and I/O placements in Design 1.}
    \label{fig:esd_sensitivity_check}
\end{figure}
To evaluate the pad-level ESD risk, we analytically calculate the first-arcing probability as depicted in Fig. \ref{fig:esd_pad_risk}. Across different die-tilt variations, corner pads statistically have the highest probability of becoming the minimum-gap region before full die-to-die contact is established.
Corner pads thus show the highest first-arcing probability, followed by pads along the edges. The center is a safer region, suggesting that critical pads should be placed closer to the die center.
As discussed in Section \ref{subsec:ESD Modeling}, ESD failure depends on both die size and the CDM voltage control level before bonding. As shown in Fig.~\ref{fig:ESD_failure}, assembling large chiplets with die areas exceeding \SI{100}{\square\milli\meter} requires tighter CDM voltage control, preferably below \SI{5}{\volt}.
Fig. \ref{fig:esd_sensitivity_check} shows the sensitivity of ESD yield in Design 1 to chiplet size, I/O placement, die tilt, and CDM voltage control. To isolate the ESD mechanism, all other process parameters are set to optimistic values so that non-ESD failures are negligible; the two tilt settings are $10^{-5}$ and $10^{-4}$ degrees. The memory chiplet consistently exhibits lower yield than the compute chiplet because its larger die area incurs a higher CDM peak current. Center I/O remains much more robust, especially at 30 V, since the center region is statistically safer than the edge and corner regions where arcing is more likely to initiate. At very low tilt, the die is nearly flat, and the minimum-gap location is influenced more by Cu dishing randomness, making the ESD risk more spatially uniform; with higher tilt, the high-risk region becomes concentrated near the edge and corners. These results suggest that ESD-induced yield loss can be reduced through tighter CDM voltage control, center-oriented I/O placement, and, when acceptable, larger tilt that sacrifices peripheral I/Os to better protect critical center bumps.

\subsection{I/O Optimization Tool Results}

Our I/O optimization tool assumes that the pad locations are fixed and cannot be altered. Only the assignments to those pads can be modified. 
The yield is evaluated as the average of simulation results (e.g., 10,000 samples), and the improvement is quantified by comparing the yields obtained before and after pad reassignment using our optimization tool. Yield improvement (Yield Imp.) is defined as the difference between pre- and post-optimization yields and is expressed in percentage points. 
Note that if even a single critical signal becomes non-functional, the entire chiplet and the system in which it is bonded becomes unusable.

We evaluate the optimization results on HBM FP-A and FP-B, as well as on chiplets from two synthetic benchmarks, Design 1 and Design 2. Design 1 is a 2-die system with a small compute chiplet next to a DRAM on a substrate, while Design 2 is a 4-chiplet configuration consisting of four large compute tiles. 
We consider three redundancy configurations: all signals critical (no redundancy), all signals redundant (two pads per signal), and a mixed case where half of the signals are critical, and the other half are redundant. In Table~\ref{tab:IO_optimization_results}, we show the I/O optimization results for single-die cases and chiplet system cases.
The marginal yield degradation (e.g., Case 12, 24, 27) is attributed to high baseline yield and near-optimal initial placement, leaving limited room for further improvement. The slight decrease is likely due to numerical variation in the simulation rather than a systematic effect.
\subsubsection{Cluster to Improve Random Cases}
Comparing the Random and Edge cases (e.g., Cases 4/5, 7/8, etc.), the Random cases exhibit lower initial yields, even though most critical signal bumps are located away from the high-risk edges. This is because random placement leads to sparse distributions of critical bumps, resulting in a larger effective area vulnerable to particle defects. After optimization, the bumps are clustered more tightly, improving yield by 2–5 \%pts.
\subsubsection{Center I/O: A Rule of Thumb for Single-Die Design}
In this single-die case, the initial center placement is already well aligned with the optimizer’s preferred direction and thus is close to the optimal solution, resulting in limited improvement after optimization.
In 2.5D systems, reach constraints limit the extent to which pads can be relocated, preventing a trivial placement of all signals near the center. Under such constraints, the optimizer is essential for balancing placement feasibility and yield improvement, as discussed in the following section.
\subsubsection{Spatial Separation of Redundant Pads under Particle Defects}
We further observe that the optimizer improves yield even in all-redundant random cases (e.g., Cases 5, 11, 17, 23), despite most bumps being located in the inner-die region. This is because redundant replicas are initially placed in close proximity, making them vulnerable to large defects such as particle-induced voids that can simultaneously affect multiple pads. The optimizer increases the spatial separation between replicas, thereby enhancing robustness. This effect is more pronounced in fine-pitch designs, leading to the notable improvement (over 5 \%pt) in Case 5.

\begin{table}[htbp]
  \centering
  \footnotesize
  \caption{I/O Optimization Results. Note that the default placements are valid do not satisfy the floorplan reach constraints for Design 1 and Design 2.}
  \begin{tabular}{c c c c|c c c}
    \toprule
    \textbf{Case} & \textbf{Die} & \textbf{Crit.} & \makecell{\textbf{Initial }\\\textbf{Place.}} & \makecell{\textbf{Base }\\\textbf{Yield (\%)}} & \makecell{\textbf{Opt. }\\\textbf{Yield (\%)}} & \makecell{\textbf{Imp.}\\ \textbf{(\%pt)}} \\
    \midrule
    1 & HBM\_A & Original & Original & 89.97 & 98.62 & 8.65 \\
    2 & HBM\_B & Original & Original & 79.07 & 96.61 & 17.55 \\
    \midrule
    3 & Comp. (L) & All Red. & Center & 100   & 100   & 0 \\
    4 & Comp. (L) & All Red. & Edge  & 97.14 & 100   & 2.86 \\
    5 & Comp. (L) & All Red. & Random & 94.23 & 100   & 5.77 \\
    6 & Comp. (L) & All Crit. & Center & 99.76 & 99.88 & 0.12 \\
    7 & Comp. (L) & All Crit. & Edge  & 94.46 & 99.83 & 5.37 \\
    8 & Comp. (L) & All Crit. & Random & 94.38 & 99.76 & 5.38 \\
    \midrule
    9 & Comp. (S) & All Red. & Center & 100   & 100   & 0 \\
    10 & Comp. (S) & All Red. & Edge  & 98.9  & 99.99 & 1.09 \\
    11 & Comp. (S) & All Red. & Random & 97.9  & 100   & 2.1 \\
    12 & Comp. (S) & All Crit. & Center & 99.97 & 99.96 & -0.01 \\
    13 & Comp. (S) & All Crit. & Edge  & 98.1  & 99.98 & 1.88 \\
    14 & Comp. (S) & All Crit. & Random & 97.96 & 99.97 & 2.01 \\
    \midrule
    15 & DRAM  & All Red. & Center & 100   & 100   & 0 \\
    16 & DRAM  & All Red. & Edge  & 97.99 & 100   & 2.01 \\
    17 & DRAM  & All Red. & Random & 96.33 & 100   & 3.67 \\
    18 & DRAM  & All Crit. & Center & 99.88 & 99.93 & 0.05 \\
    19 & DRAM  & All Crit. & Edge  & 96.67 & 99.86 & 3.19 \\
    20 & DRAM  & All Crit. & Random & 96.3  & 99.91 & 3.61 \\
    \midrule
    21 & Design 1 & All Red. & Center & 100   & 100   & 0 \\
    22 & Design 1 & All Red. & Edge  & 96.89 & 100   & 3.11 \\
    23 & Design 1 & All Red. & Random & 94.16 & 100   & 5.84 \\
    24 & Design 1 & All Crit. & Center & 99.95 & 99.86 & -0.09 \\
    25 & Design 1 & All Crit. & Edge  & 95.25 & 99.89 & 4.63 \\
    26 & Design 1 & All Crit. & Random & 93.98 & 99.91 & 5.93 \\
    \midrule
    27 & Design 2 & All Crit. & Center & 99.36 & 98.99 & -0.37 \\
    28 & Design 2 & All Crit. & Edge  & 80.84 & 99.19 & 18.36 \\
    29 & Design 2 & All Crit. & Random & 80.16 & 99.04 & 18.89 \\
    \bottomrule
  \end{tabular}
  \label{tab:IO_optimization_results}
\end{table}

\begin{table}[htbp]
  \centering
  \footnotesize
  \caption{Die Bump Counts and Optimization Time}

    \begin{tabular}{ccccc}
    \toprule
    \textbf{Die} & \textbf{Pitch (um)} & \textbf{\# Dies} & \textbf{\# Bumps} & \multicolumn{1}{l}{\makecell{\textbf{Avg. Opt.} \\ \textbf{Time (s)}}} \\
    \midrule
    Comp. (L) & 10    & 1     & 272484 & 343.09 \\
    Comp. (S) & 5     & 1     & 195364 & 39.34 \\
    DRAM  & 5     & 1     & 494209 & 243.47 \\
    HBM\_A \cite{JEDEC_HBM4} & 45    & 1     & 16148 & 72.30 \\
    HBM\_B \cite{JEDEC_HBM4} & 45    & 1     & 18236 & 126.83 \\
    Design 1 & 5     & 2     & 689573 & 832.48 \\
    Design 2 & 10    & 4     & 1089936 & 694.43 \\
    \bottomrule
    \end{tabular}%
  
  \label{tab:bump_counts}
\end{table}

\begin{figure}
    \centering
    \includegraphics[width=1.0\linewidth]{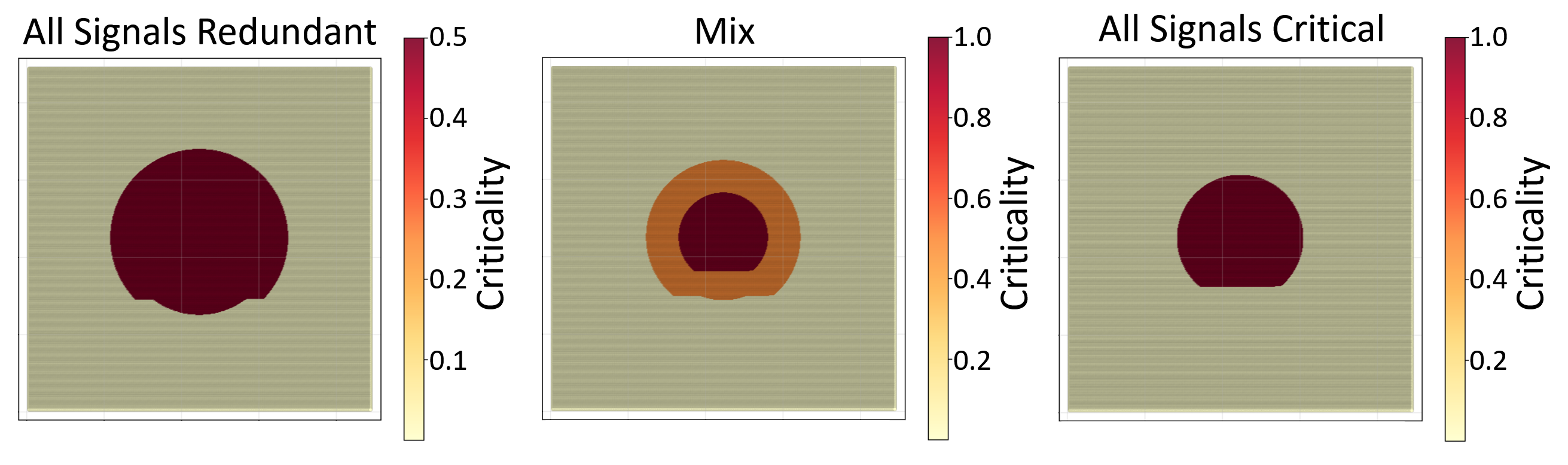}
    \caption{Single Die Optimized for 3D. This example is for the compute small die in Design 1 for 3 different levels of redundancy.}
    \label{fig:3d_cases}
\end{figure}

\begin{figure}
    \centering
    \includegraphics[width=0.8\linewidth]{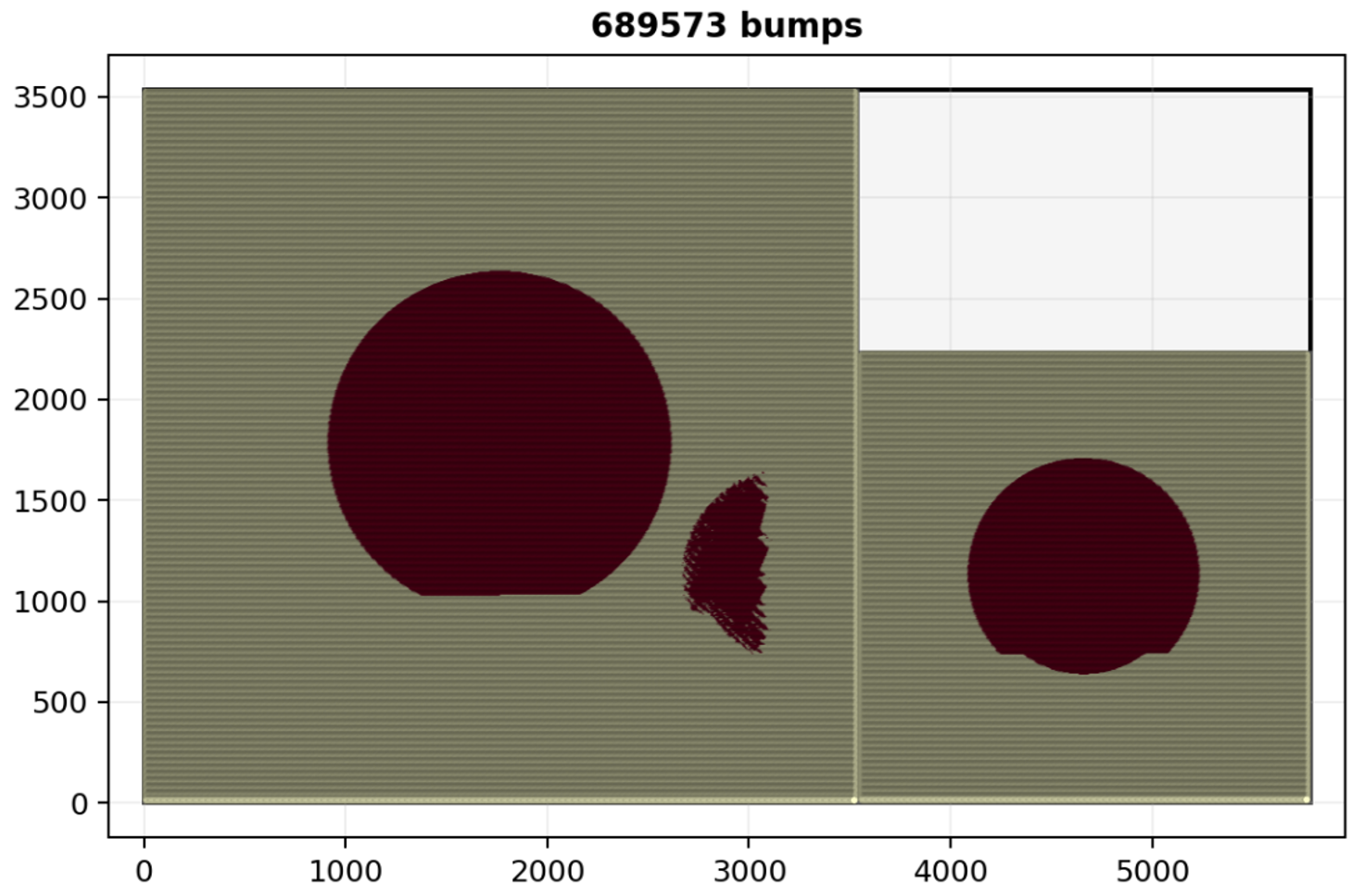}
    \caption{Design 1 Optimized Critical Bump Locations. Axis units are in $\mu$m and the maximum permitted distance between connected pads is 2 mm.}
    \label{fig:design_1}
\end{figure}

\begin{figure}
    \centering
    \includegraphics[width=0.55\linewidth]{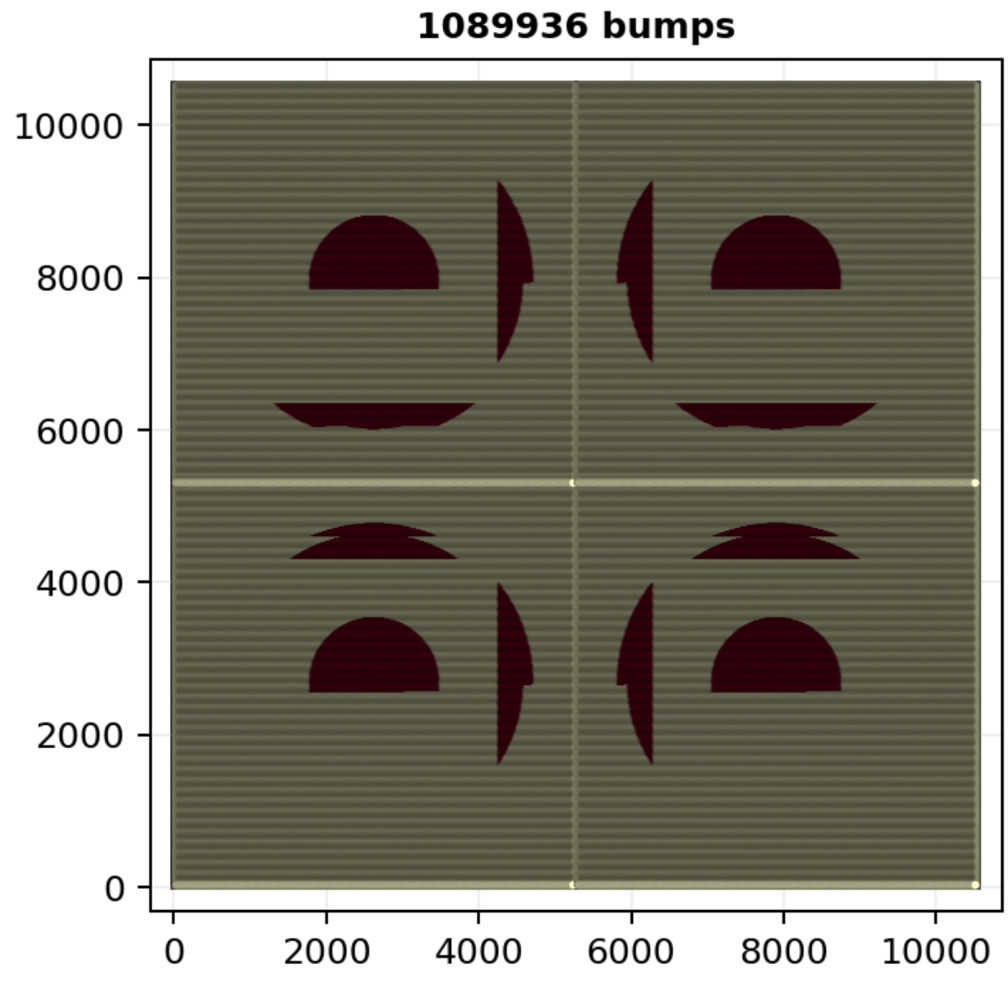}
    \caption{Design 2 Optimized Critical Bump Locations. Axis units are in $\mu$m and the maximum permitted distance between connected pads is 2 mm.}
    \label{fig:design_2}
\end{figure}


\subsection{Design Guidelines}

Key insights from our study include:

\begin{itemize}
    \item I/O assignment affects ESD robustness. Critical signals should not be placed on corners and edges. Protection can be improved by redistributing pads or surrounding the die with power/ground pads that act as safe ESD draining paths in regions of likely first contact. This reduces the need for ESD protection diodes.
    \item Particle-induced voids are random but localized. Because one particle can break multiple nearby bonds, redundant pads should be spatially distributed, whereas critical (non-repairable) signals should be clustered to minimize the critical area vulnerable to particle-induced failures.
    \item The edge placement method may be ideal for interconnect length, but it is bad for yield. Center placed I/Os are good for yield, but increase interconnect length and may not always be possible.
\end{itemize}

For the results of optimizing the bump map as in Fig. \ref{fig:3d_cases}, we see that bumps move toward the center of the bump map without reach constraints, as in a 3D stacked case. 
In the Mix case, the optimizer prioritizes placing critical signal bumps within the available safe regions, assigning them to the most reliable locations due to their higher criticality, while redundant bumps are placed in less favorable regions.

In Figures \ref{fig:design_1} and \ref{fig:design_2}, we show the results of using our I/O optimization tool while accounting for shared nets using anchor point constraints that ensure assignments will keep the distance between corresponding pads on the two neighbor dies below the given reach distance.

\section{Conclusion} \label{sec:conclusion}
This paper presents the first I/O planning framework for yield improvement in chiplet systems using hybrid bonding, accounting for both ESD and particle-induced defects, as well as key factors considered in prior hybrid bonding yield models. Our I/O optimization framework accounts for these failure mechanisms to reduce failure probability without increasing die area and while respecting reach and floorplanning constraints. Our tool improved yield by up to 19.9\%pts on our example systems. In future work, we aim to incorporate the impact of bump relocation on timing and performance, enabling a unified co-optimization.

\bibliographystyle{IEEEtran}
\bibliography{main}

\end{document}